# Numerical Analysis of Wetting Effect on Microstructured $SiO_2$ Antireflection Coatings

Yu. E. Geints[1,*], I.V. Minin[2], O.V. Minin[2]

[1]V.E. Zuev Institute of Atmospheric Optics, 1 Acad. Zuev square, Tomsk, 634021, Russia
[2]Tomsk Polytechnic University, Lenina 36, Tomsk, 634050, Russia
*Corresponding author: ygeints@iao.ru

## Abstract

The effect of water wetting on the performance of microstructured antireflection coatings based on $SiO_2$ nanospheres for solar-energy applications is investigated using the finite-difference time-domain method. To the best of our knowledge, this is the first direct comparison of solar-spectrum-integrated transmittance and reflectance for ordered hexagonal close-packed (HCP) and randomly packed (RP) nanospheres under dry conditions, continuous water-film coverage, and nanodroplet condensation in the superhydrophobic Cassie–Baxter regime, including oblique illumination. In the dry state, both coating types substantially reduce reflection compared with bare fused silica; the ordered structure exhibits more pronounced resonant features, whereas the random structure provides a smoother, broader-band response. Wetting produces fundamentally different behavior: for close-packed structures, a continuous water film and condensate increase reflectance by filling the pores and raising the effective refractive index, whereas for random packing, reflectance decreases owing to the lower packing density and suppression of Bragg resonances. In particular, under normal incidence, the solar-spectrum-integrated reflectance of the wetted RP structure is approximately 0.6%, compared with 2.4% for HCP; under oblique illumination, the corresponding values are approximately 2.2% and 6.4%. Hydrophobization of the textured coating makes it possible to retain low reflectance during moisture condensation. The results indicate that randomly packed, small-radius, monodisperse $SiO_2$ nanospheres with hydrophobic surface properties are preferable for stable broadband antireflection under practical operating conditions.

## 1. Introduction

Microstructured antireflection (AR) coatings include both conventional porous $SiO_2$ sol–gel films and more complex multilayer nanoporous systems, whose optical properties are governed not only by chemical composition but also by porosity, layer thickness, and structural gradients. A key challenge in designing such coatings is to achieve an optimal balance between low reflectance, broadband performance, and manufacturing reproducibility. Several studies have demonstrated that introducing porosity into sol–gel-derived silica films can substantially decrease their effective refractive index, bringing it closer to the value required for efficient antireflection on glass substrates. Furthermore, the refractive index and other optical properties can be tailored by controlling the sol–gel synthesis conditions, porosity, deposition parameters, and thermal treatment [1-4]. In more complex multilayer architectures, algorithm-based optimization makes it possible to design coatings that maintain low reflectance not only at normal incidence but also over a broad range of incidence angles. In this context, porosity provides a convenient means of expanding the range of achievable refractive indices [5].

Antireflection coatings based on microspheres and nanoparticles have attracted considerable interest because their optical performance can be tailored through particle packing, porosity, and the resulting spatial variation in the effective refractive index at the air–coating interface. In particular, self-assembly and solution-based deposition techniques offer relatively simple and potentially scalable routes to producing such coatings over large areas, without requiring the complex nanolithographic processing often used to fabricate moth-eye structures [5-7]. Their practical performance, however, is strongly affected by ambient humidity and water adsorption. Water uptake into the pores of silica-based coatings increases their effective refractive index, thereby weakening the antireflection effect. This effect has been experimentally demonstrated even in highly optimized porous $SiO_2$ films with ultralow refractive indices and has also been observed in durability tests under elevated humidity and outdoor exposure conditions [8-10]. Consequently, current approaches to AR-coating optimization increasingly address not only geometry and porosity but also structural stabilization, wettability control, and protection against moisture saturation. These factors are particularly important for the long-term operation of coatings in optical and energy-conversion devices.

Microsphere- and nanosphere-based antireflection coatings are among the most technologically accessible and physically well-founded approaches to reducing parasitic reflection at interfaces between media with different refractive indices. Their operation relies on the formation of an intermediate optical layer whose effective refractive index lies between those of air and the substrate, thereby reducing the amplitude of the reflected wave and increasing the fraction of light coupled into the active volume of an optical element [11-15]. Unlike conventional multilayer interference coatings, whose spectral response is primarily governed by the optical thicknesses of individual layers and is generally sensitive to the angle of incidence, microstructured antireflection layers composed of $SiO_2$ nanospheres or nanopores provide additional degrees of freedom for tailoring their optical properties. In particular, variations in particle size, packing density, and porosity can modify the effective refractive-index profile and introduce additional scattering and resonant effects, thereby enabling control over the spectral response of the coating [11, 13, 16, 17]. As demonstrated in [18], the structural arrangement of a coating can significantly affect its optical properties even when the average porosity is the same. Another advantage is that these structures can be fabricated over large areas using self-assembly, convective deposition, layer-by-layer assembly, or natural lithography, making them promising for solar energy, optoelectronics, and wide-angle photonics [11, 13, 14].

AR coatings are particularly important in solar-energy applications because even a relatively small reduction in reflection from the front surface of a solar cell can noticeably increase its short-circuit current and overall conversion efficiency. Both single-layer interference coatings and porous nanostructured layers, which provide broader-band and angle-dependent reflection suppression, are used in silicon, perovskite, and hybrid solar cells [14, 18, 19]. For practical devices, it is important not only to minimize reflection near a single wavelength but also to maintain the antireflection effect across the AM1.5G solar spectrum and ensure coating durability under environmental stress, including humidity, thermal cycling, and surface contamination. Accordingly, recent developments increasingly move beyond simple thickness optimization toward hierarchical porous architectures that combine optical efficiency, mechanical stability, and compatibility with industrial coating processes [8].

Optimization of the antireflection properties of porous metacoatings based on sol–gel particles remains an important problem in optics, photonics, and solar energy. The central challenge is to achieve low effective refractive index, sufficient mechanical strength, moisture resistance, and structural reproducibility simultaneously. The sol–gel approach provides a relatively straightforward means of fabricating nanostructured $SiO_2$ layers with controllable porosity, thickness, and refractive-index dispersion [1, 5, 15]. Their sensitivity to moisture presents an additional difficulty: water adsorption increases the effective refractive index and degrades AR performance, producing the so-called optical-breathing effect and reducing coating stability [8]. Recent porous metasurfaces have shown that hybrid architectures and spatial control of porosity can combine structural coloration, resonant enhancement, and sensitive interaction with the surrounding environment [20]. This motivates the development of sol–gel metacoatings in which the AR effect is optimized not only through the average refractive index but also through the architecture of the surface relief and pores, the refractive-index gradient, and the multilayer organization of the coating.

In our previous studies [18, 21], we showed that nanostructured $SiO_2$-based antireflection coatings can substantially reduce the reflectance of optical elements by forming an intermediate layer whose effective refractive index lies between those of air and the substrate. Numerical simulations of coatings composed of close-packed nanospheres and vertical nanopores demonstrated that optimization of layer thickness and porosity can noticeably reduce reflectance in the visible and near-infrared ranges and, in some cases, approach the quarter-wave antireflection condition [18]. These results are consistent with earlier findings that porous $SiO_2$ films produced by the sol–gel method provide a low refractive index and high transparency [1], as well as with observations that water adsorption can significantly impair the AR effect by increasing the effective refractive index [8]. Thus, the key challenge in further optimizing such coatings is to reconcile low reflectance and broadband operation with environmental stability [5].

From an optical perspective, $SiO_2$-nanosphere-based AR coating considered in this study provides graded refractive-index matching at the air–semiconductor interface and thereby suppresses Fresnel losses over the solar-radiation wavelength range (300–1200 nm). This antireflection mechanism is particularly relevant to crystalline-silicon (c-Si) photovoltaics, CIGS/CIS thin-film cells, and multijunction GaAs structures [22], in which reflection losses and the angular dispersion of optical coupling substantially limit the amount of radiation reaching the active region. Similar coatings are also promising for perovskite solar cells (PSCs), thin-film silicon, flexible, and organic devices; however, the nanosphere radius and volume fraction, layer thickness, and effective refractive index must be tailored to the specific cell architecture and deposition conditions [23]. The key physical advantage of these coatings across all of these applications is the combination of broadband graded-index antireflection with a degree of robustness of the optical response to changes in incidence angle and polarization, which is important under real solar-module operating conditions.

Despite the large number of studies on porous and nanosphere-based AR coatings, the effects of air humidity and the associated surface states, namely, a continuous water film and nanodroplet condensation in the superhydrophobic regime, on solar-spectrum-integrated antireflection performance remain insufficiently understood. Most existing studies analyze spectral dependences at normal incidence and do not provide a direct comparison between ordered and random nanosphere packing, particularly under oblique incidence and in the presence of water. Yet these integrated parameters determine the actual gain in solar-cell efficiency, while resistance to wetting is critical for long-term coating operation. The aim of this study is therefore to use FDTD (finite-difference time-domain) simulations to investigate the effect of air humidity on the performance of microstructured antireflection coatings based on close-packed and randomly distributed $SiO_2$ nanospheres. The study analyzes both spectral and solar-spectrum-integrated transmittance and reflectance at normal and oblique incidence and identifies the conditions, under which the superhydrophobic Cassie–Baxter regime can preserve antireflection performance during condensation of atmospheric moisture.

## 2. Model of the AR-Coating Structure

The commercial Lumerical FDTD solver was used to model the AR coating. The solver numerically solves Maxwell’s equations for the electromagnetic field using the FDTD method. The light-transporting stack (LTS) was represented by an array of homogeneous silica ($SiO_2$) spheres positioned on top of a solid silica layer with a thickness of $d = 600$ nm (Fig. 1(a)). The spheres have submicrometer diameters ($D = 2R$) and can be arranged in two different spatial configurations: a hexagonal close-packed lattice (HCP) or a random-particle (RP) arrangement, as shown in Fig. 1(b). In the latter case, the packing is less dense, and the sphere radii are not identical; instead, they are generated with a 50% size spread (within $R_{\text{min}}…R_{\text{max}}$) around the mean radius $R$. The model also allows the number of close-packed nanoparticle (NP) layers, $N_L$, to be varied.

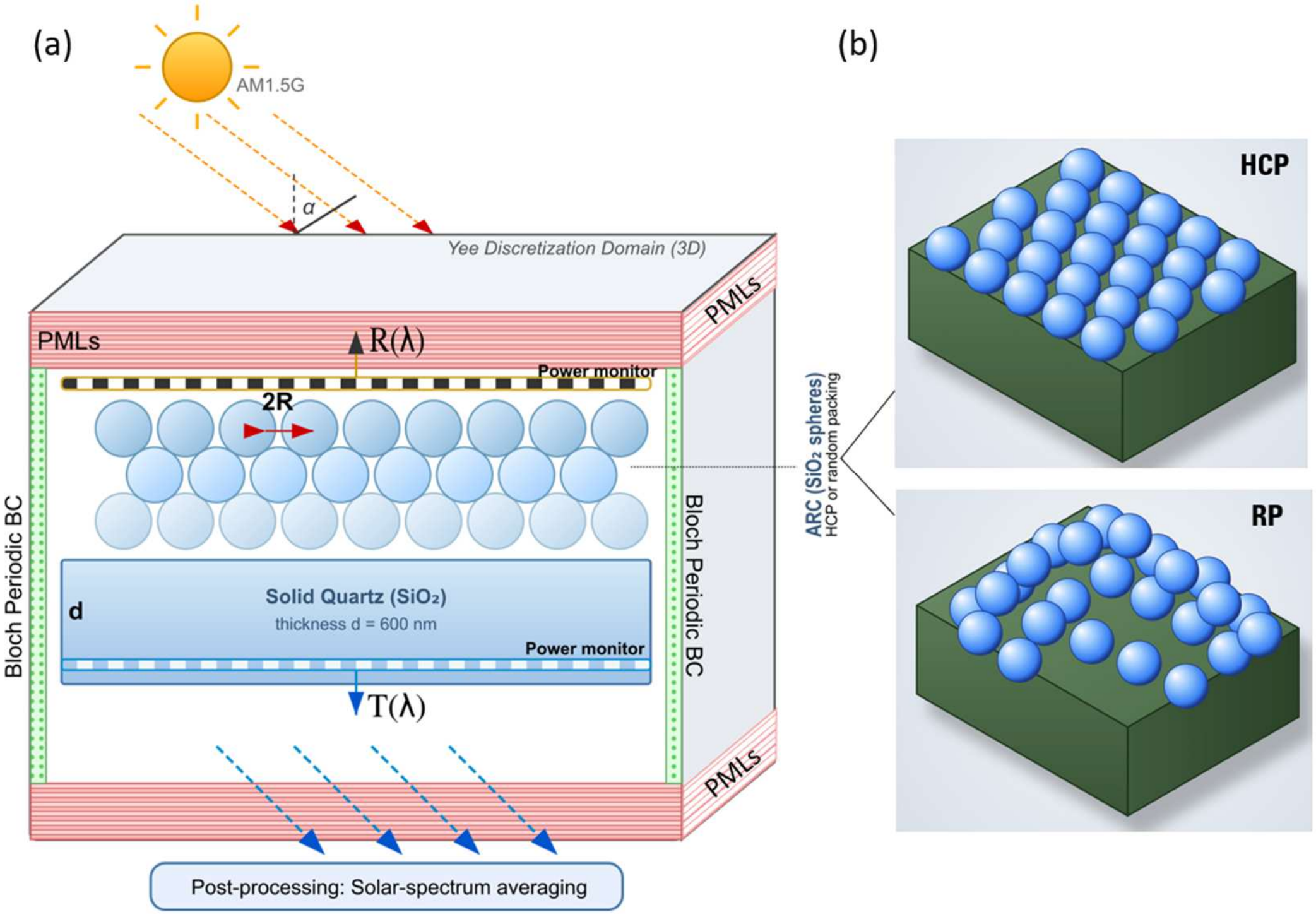

Fig. 1. FDTD model of the antireflection coating (ARC): (a) three-dimensional computational domain (Yee-cell domain) containing the light-transporting stack (LTS), which consists of layers of silica spheres ($SiO_2$) with diameter $2R$ on a solid silica layer of thickness $d = 600$ nm. The boundary conditions (perfectly matched layers (PMLs) and Bloch-periodic boundaries), the angle of incidence $α$ of the AM1.5G solar radiation, and the power monitors used to record the reflection $R(λ)$ and transmission $T(λ)$ spectra are indicated; (b) spatial arrangements of the $SiO_2$ spheres showing hexagonal close packing (HCP) and random-particle (RP) distribution.

---

The structure is illuminated from above by light with wavelength $λ$ within the standard terrestrial solar spectrum (AM1.5G), at a specified zenith angle $α$. As shown in Fig. 1(a), the LTS is placed within a three-dimensional Yee-cell computational domain. Bloch-periodic boundary conditions are applied to the lateral boundaries, while the upper and lower boundaries are terminated by 12 perfectly matched layers (PMLs). The computational mesh is generated automatically and uses an adaptive discretization algorithm with a minimum spatial step of 0.25 nm and a minimum time step of 0.02 fs. During the simulation, the spatiotemporal distributions of the electromagnetic fields (**E**, **H**) in the vicinity of the LTS are calculated, and the spectral energy transmittance $T(λ)$ and reflectance $R(λ)$ of the structure are obtained. Power monitors are placed above and below the LTS to record the reflected and transmitted optical power, respectively. A dedicated script is used to post-process the raw spectral data and calculate the solar-spectrum-weighted transmittance $T_{sol}$ and reflectance $R_{sol}$ using the following expressions:

$$T_{sol} = \left[ \int\limits_{300\,nm}^{1200\,nm} P_{sol}(\lambda)\, d\lambda \right]^{-1} \int\limits_{300\,nm}^{1200\,nm} P_{sol}(\lambda) T(\lambda)\, d\lambda \qquad (1);$$

$$R_{sol} = \left[ \int\limits_{300\,nm}^{1200\,nm} P_{sol}(\lambda)\, d\lambda \right]^{-1} \int\limits_{300\,nm}^{1200\,nm} P_{sol}(\lambda) R(\lambda)\, d\lambda . \qquad (2)$$

For unpolarized solar radiation, the results are additionally averaged over the *s*- and *p*-polarized components.

To model wetting of the nanostructured AR coating due to precipitation or condensation of atmospheric moisture, the LTS model was supplemented either with a thin water film, as shown in Fig. 2(b), or with a layer of small water droplets with a mean size of 100 nm (Fig. 2(c)) placed above the entire structure. The latter case represents a rough superhydrophobic surface in the Cassie–Baxter state, in which a water droplet does not fill the nanoscale relief but instead rests on its protrusions while retaining an approximately spherical shape. The actual contact area between the droplet and the protrusions is therefore minimal, and the water contact angle may exceed $3\pi/4$ [24]. Partial hydrophobicity can be imparted to a silica AR surface, for example, by treating the nanoparticles with fluorosilanes such as PFOTES and related compounds [25], or with hexamethyldisilazane (HMDS) vapor [26].

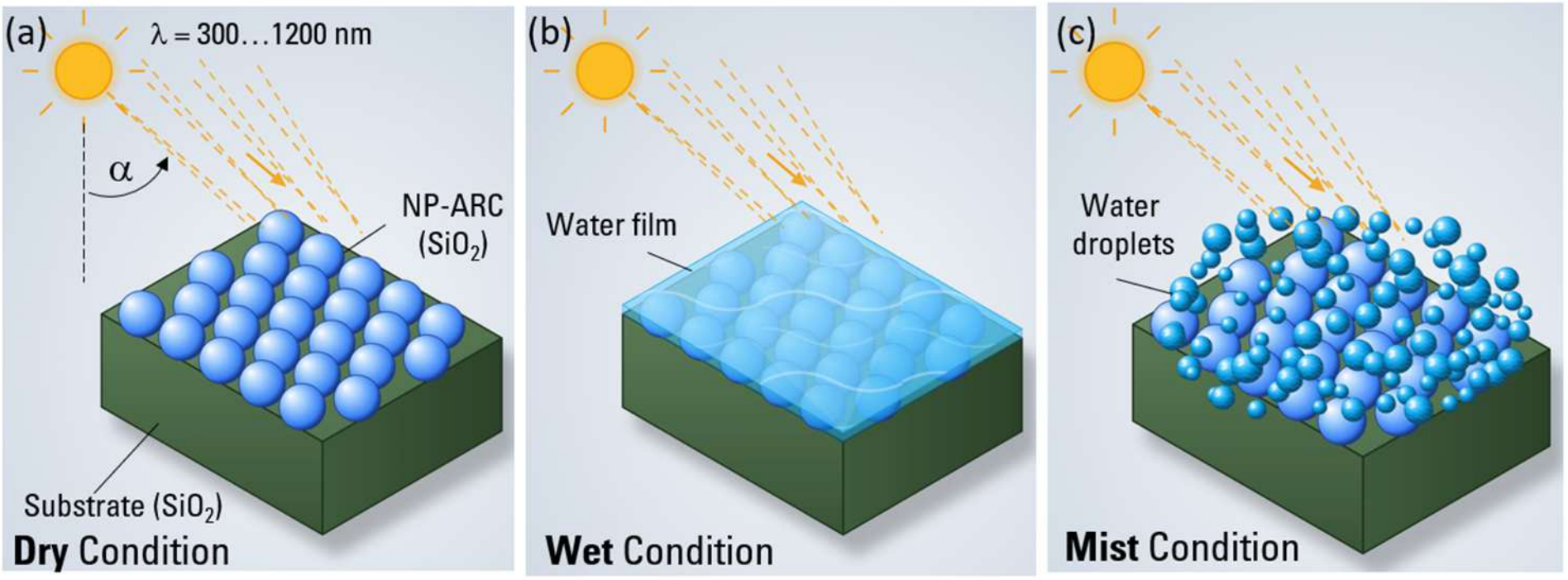

Fig. 2. Surface states considered for the $SiO_2$-nanoparticle antireflection coating (NP-ARC) over the wavelength range $\lambda$ = 300–1200 nm: (a) dry surface (Dry Condition); (b) coating covered by a continuous water film (Wet Condition); (c) condensation of water nanodroplets with diameters of approximately 100 nm in the superhydrophobic Cassie–Baxter regime (Mist Condition).

## 3. Simulation Results and Discussion

### a. *Effect of ARC Type under Dry Conditions*

We first consider the performance of the two types of nanosphere-based AR coatings introduced above under so-called dry conditions, i.e., in the absence of a water film or fog droplets on the surface. To demonstrate the antireflection effect of the nanostructured $SiO_2$-nanosphere layer, Fig. 3 presents the calculated spectral transmittance $T(\lambda)$ and reflectance $R(\lambda)$ for three dry silica-surface configurations: bare silica without nanoparticles (Bare), an ordered layer of 50-nm-radius $SiO_2$ nanospheres in a hexagonal close-packed arrangement (HCP), and a layer of randomly distributed nanospheres (RP). The upper panel shows transmittance on an expanded scale, while the lower panel shows reflectance on a logarithmic scale; the colored background indicates the AM1.5G solar spectrum.

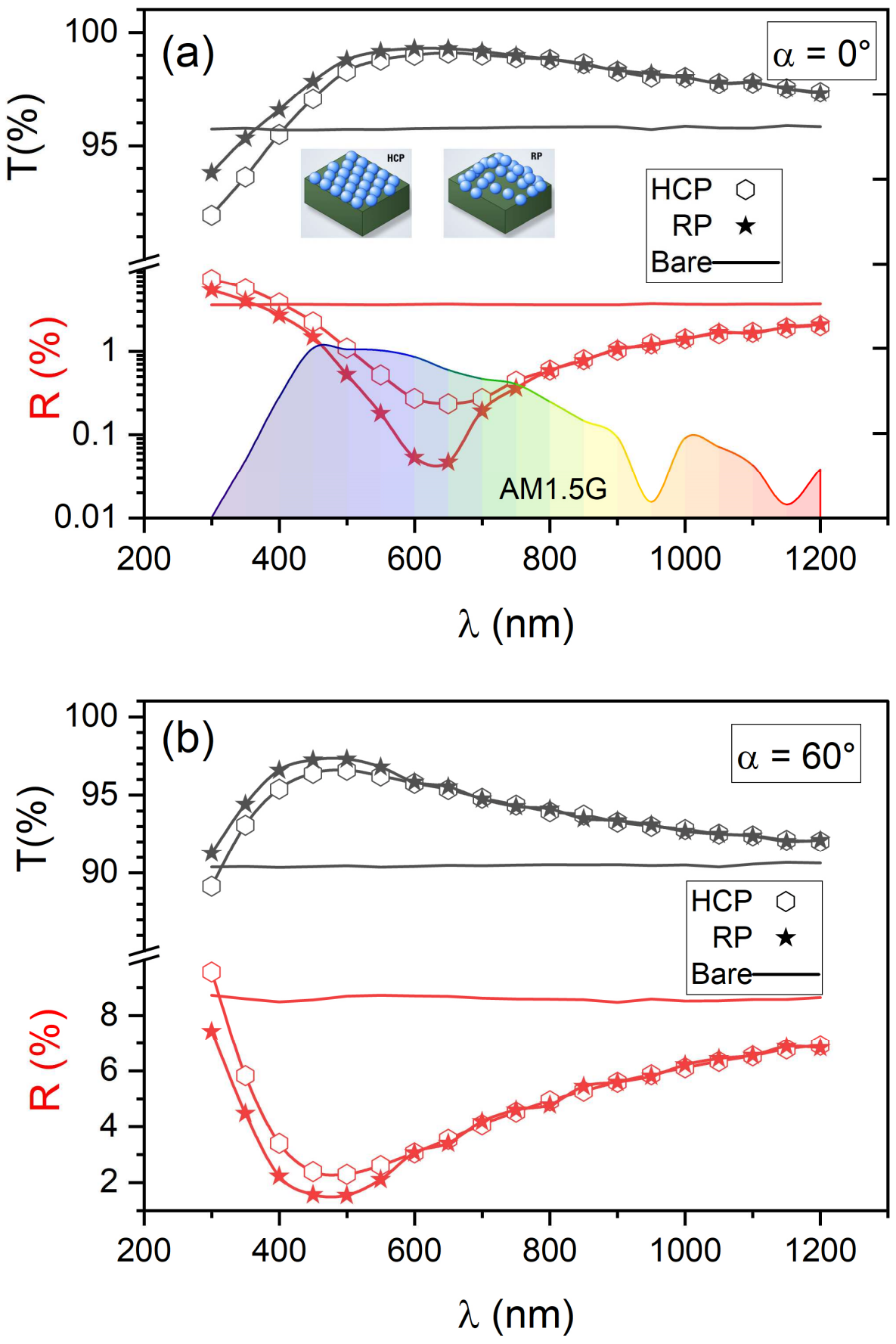

Fig. 3. Calculated spectral transmittance $T(\lambda)$ and reflectance $R(\lambda)$ of dry silica surfaces at incidence angles of (a) 0° and (b) 60°. The curves correspond to bare silica without nanoparticles (Bare, solid line), hexagonally close-packed $SiO_2$ nanospheres (HCP, $R = 50$ nm, open circles), and randomly distributed $SiO_2$ nanospheres (RP, asterisks). The AM1.5G solar spectrum is shown by the colored background.

The silica-nanosphere layer clearly acts as an antireflection coating by providing a gradual transition in the effective refractive index $n_e$ from air ($n_m = 1$) to silica ($n_s \approx 1.47$), thereby suppressing Fresnel reflection at the interface. As a result, the transmittance of the entire structure increases noticeably in the visible and near-infrared ranges, while reflectance decreases compared with bare silica. For a bare surface at normal incidence, the transmittance curve is nearly flat at approximately $T \approx 95.7\%$ over the entire spectral range, while the reflectance is approximately 2–3% and varies only weakly with wavelength, corresponding to residual Fresnel reflection at the air–$SiO_2$ interfaces. The dispersion of silica is weak over the range considered, so these spectra provide a baseline against which the effect of nanostructuring can be assessed. Note that both nanosphere-based ARCs have approximately the same effective refractive index, $n_e \approx 1.24$, according to the Maxwell–Garnett effective-medium model:

$$n_e^2 = n_m^2 \frac{n_s^2 + 2n_m^2 + 2\delta\left(n_s^2 - n_m^2\right)}{n_s^2 + 2n_m^2 - \delta\left(n_s^2 - n_m^2\right)}, \tag{3}$$

where $\delta$ is the nanoparticle volume fraction in the ARC. For a single layer of close-packed HCP spheres, $\delta$ is approximately 0.61, whereas for the RP particle arrangement the filling fraction depends on the size distribution and, in our simulations, is on average no lower than 0.55–0.58.

For the HCP structure, the transmittance of the AR layer in the UV range is lower than that of the bare surface, reaching approximately 92% at 300 nm. It then rises rapidly to about 99% over the 550–700 nm range before gradually decreasing to approximately 97% in the near-infrared ($\lambda > 1000$ nm). The reflectance of the ordered HCP layer is higher than that of bare silica in the UV, exhibits a pronounced minimum in the visible range around 600–700 nm, and increases again to approximately 1–1.5% at a wavelength of 1200 nm. This behavior is associated with interference and diffraction effects in the ordered photonic-crystal-like nanosphere layer. The quarter-wave antireflection condition for the $D$-thick nanosphere layer is best satisfied in the visible range, whereas the refractive-index matching deteriorates in the UV and near-infrared, where resonant scattering features become more pronounced.

For the RP structure with randomly distributed nanoparticles, the transmittance $T(\lambda)$ exhibits a broader and smoother maximum of approximately 99% in the visible range. In the UV, the transmittance at 300 nm is higher than for HCP and is approximately 94%; at $\lambda = 1200$ nm, both nanostructures yield similar transmittance values of approximately 97–98%. The RP layer also exhibits a broad reflectance minimum over the 600–800 nm range, with reflectance increasing toward the HCP level at 1200 nm. Random particle positions and size dispersion suppress sharp Bragg and diffraction resonances, so the RP structure behaves as a smoother, broader-band graded-index AR coating. Overall, Fig. 3 shows that a nanostructured layer of $SiO_2$ nanospheres substantially improves the optical performance of the silica surface across the solar spectrum. Meanwhile, the HCP structure exhibits more pronounced resonant features, whereas the RP structure provides more uniform broadband antireflection.

A comparison of the spectra at the two illumination angles in Figs. 3(a) and 3(b) shows that increasing the angle of incidence $\alpha$ degrades the overall antireflection performance, i.e. $T$ decreases, $R$ increases, and the resonant minima and maxima shift and become less pronounced.

The ordered HCP structure provides a deeper and narrower reflectance minimum at normal incidence but undergoes stronger degradation at oblique incidence. The randomly distributed RP structure has a less pronounced minimum but offers broader-band performance and better angular stability. This behavior is primarily due to the increase in the effective optical thickness of the nanosphere layer and changes in the Fresnel coefficients at the interfaces as the incidence angle increases. Indeed, for unpolarized solar radiation, the *s*- and *p*-polarized components are averaged. At oblique incidence, the *s*-polarized component exhibits stronger reflection, whereas the *p*-polarized component can exhibit a reflectance minimum near the Brewster angle (approximately 56° in the visible range). Consequently, increasing the incidence angle generally reduces transmittance by a few percent (2–3%) and markedly increases reflectance, particularly in the UV and near-infrared ranges. The spectral features shift toward shorter wavelengths owing to the increased effective optical path.

The effect of ARC thickness on antireflection performance is also of interest because deviations from the optimal thickness $h = \lambda/(4n_e)$ may occur during fabrication of a nanosphere layer. Such deviations may result either from uncontrolled changes in the diameter $D$ of the spheres in a single layer or from changes in the number of layers $N_L$ while keeping the nanosphere size fixed. Figure 4 presents simulations of the HCP nanoparticle coating for these two approaches to varying ARC thickness.

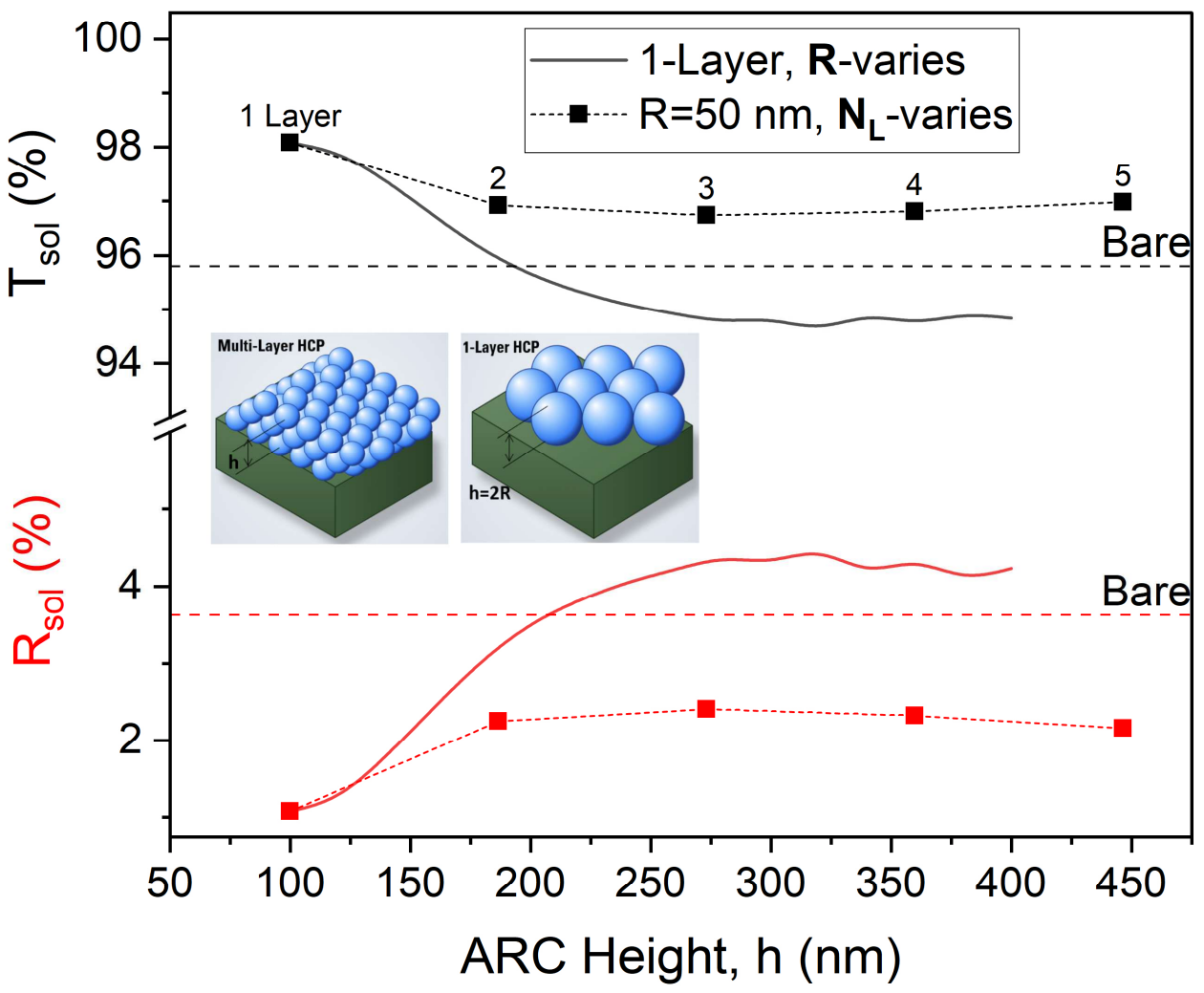

Fig. 4. Solar-spectrum-integrated transmittance $T_{sol}$ and reflectance $R_{sol}$ of a close-packed $SiO_2$-nanosphere coating at normal incidence as functions of ARC height h. The solid curve corresponds to a single-layer structure with variable sphere radius R; the squares represent a structure with fixed $R = 50$ nm and a variable number of layers $N_L$. The dashed lines indicate bare silica without nanoparticles. The insets schematically show multilayer and monolayer HCP nanosphere arrangements with the same effective thickness.

As follows from Fig. 4, the antireflection performance of the nanosphere layer is determined not only by its effective refractive index but also by its thickness, since the optical thickness of the layer is important for graded-index and interference matching. The best performance is obtained near $h \approx 100$ nm, which, for sphere radius 50 nm, corresponds to a monolayer HCP structure and is close to the quarter-wave condition in the visible range. In this case, $T_{sol}$ reaches approximately 98%, while $R_{sol}$ decreases to 1.1–1.3%; by comparison, bare silica has $T_{sol} \approx 95.7\%$ and $R_{sol} \approx 3.5\%$.

A further increase in ARC height by increasing the sphere radius in a single-layer structure leads to a monotonic deterioration in the integrated optical performance. At $h \approx 200$ nm, transmittance decreases to approximately 96.5% and reflectance increases to 2.5%; at $h \approx 300$ nm, $R_{sol}$ reaches approximately 3.8%, and at $h \approx 400$ nm it exceeds 4%. Physically, as the particle radius increases, the layer can no longer be described as a homogeneous effective medium within the Maxwell–Garnett model, because the particle size becomes comparable to the wavelength in the material. Mie scattering, excitation of higher-order multipole modes, and interference effects in the ordered sphere lattice become stronger in the visible and near-infrared ranges [16], and the quarter-wave condition is no longer satisfied in the central part of the solar spectrum. Consequently, a single-layer coating with large spheres giving $h \geq 300$ nm exhibits higher solar-spectrum-integrated reflectance than even bare silica, despite remaining formally nanostructured.

A different trend is observed when the nanosphere radius is fixed and the number of layers $N_L$ is increased. In this case, the ARC height h increases through the addition of layers, while the size of the individual scatterers remains small compared with the wavelength. The effective-medium description therefore remains applicable over a wider parameter range, and scattering is substantially weaker than in structures containing larger spheres. When the number of layers increases from one to several, $T_{sol}$ decreases to 96.5–97% and $R_{sol}$ increases to 2.1–2.3%, after which both dependences approach a plateau. This saturation reflects competition between the increasing optical thickness of the layer and the preservation of a sufficiently gradual effective-index profile. A multilayer structure composed of small spheres remains superior to bare silica in terms of solar reflectance even at a relatively large AR-layer thickness of $h \approx 400$ nm, because the additional layers do not produce such a strong increase in Mie resonances and preserve the broadband character of the antireflection response.

These results lead to an important practical recommendation for the fabrication of multilayer AR coatings. Increasing the coating thickness by increasing the sphere diameter is less effective and less robust than increasing the number of layers composed of small, monodisperse particles. Under practical conditions, where some size dispersion and deviations from the optimal height are inevitable, a structure with a fixed, small particle size and a controlled number of layers is preferable because it maintains low solar-spectrum-integrated reflectance over a broader thickness range.

### *b. Effect of Humidity on ARC Performance*

We now examine how the presence of water on the surface of the LTS, either as a thin film or as an ensemble of spherical droplets, affects the antireflection properties of the ARC. The structures shown in Figs. 2(b) and 2(c) were used to model this effect. In both cases, the water-layer thickness was approximately equal to the height of the nanoscale relief ($h \approx 2R$), and the water-droplet size distribution was assumed to be normal, with a mean radius of $R = 50$ nm.

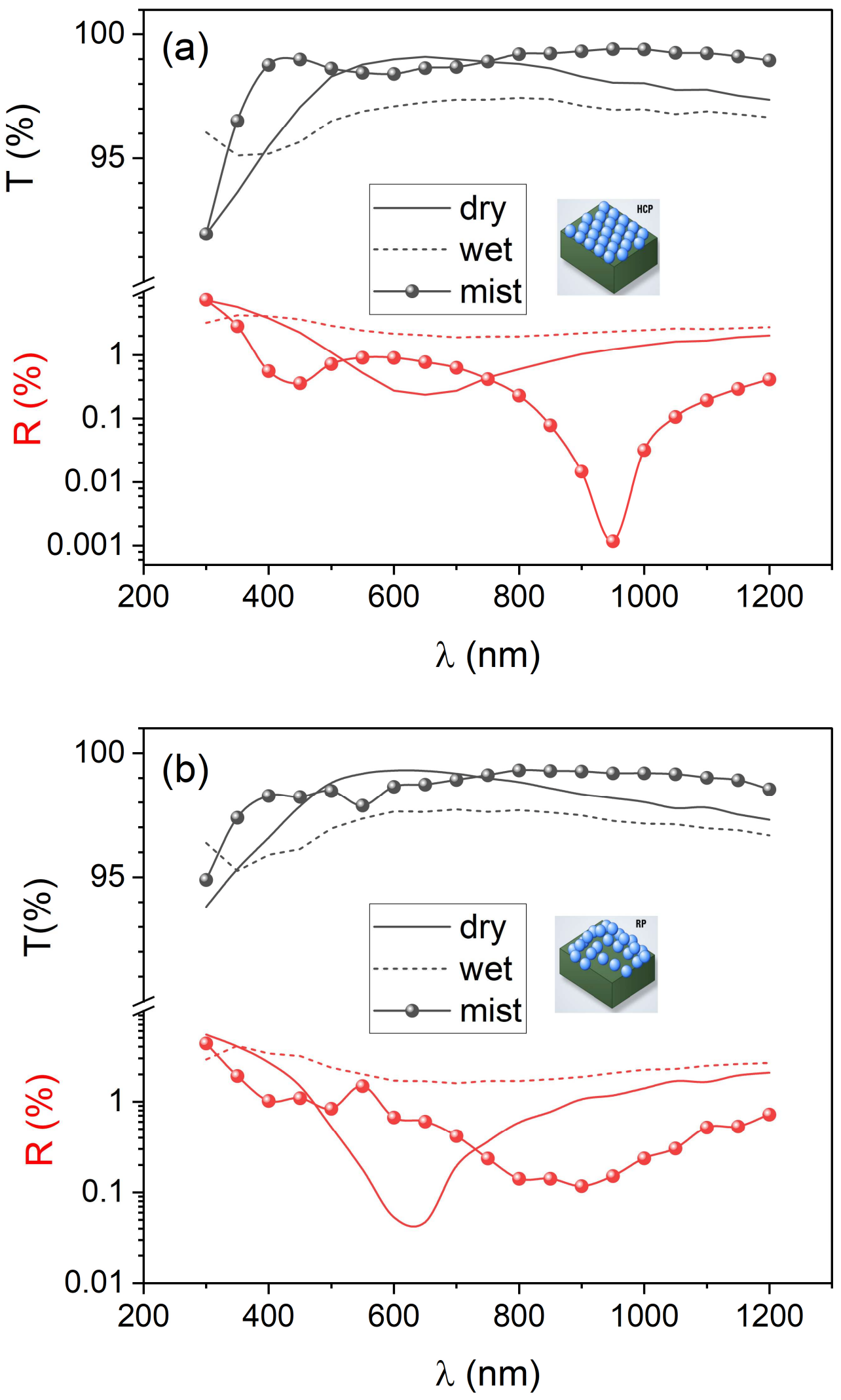

Fig. 5. Calculated spectral transmittance $T(\lambda)$ and reflectance $R(\lambda)$ for different wetting conditions of the ARC at normal incidence, for (a) close-packed and (b) randomly distributed silica nanospheres. The dry coating (solid line), a continuous water film on a wetted surface (wet, dashed

line), and condensation of water nanodroplets in the superhydrophobic Cassie–Baxter regime (mist, symbols) are shown. Wavelength range: $\lambda = 300–1200$ nm.

Figure 5 illustrates the effect of wetting on the transmittance and reflectance spectra of the nanostructured $SiO_2$-nanosphere ARC at normal incidence. Two nanoparticle arrangements are compared: hexagonal close packing (HCP, panel (a)) and random packing (RP, panel (b)), each considered in three states: dry, covered by a continuous water film on a wettable surface, and exposed to water-nanodroplet condensation in the superhydrophobic Cassie–Baxter regime. In the dry state, the porous nanosphere layer operates as a nearly ideal graded-index antireflection layer. As noted above, the HCP structure exhibits more pronounced interference and diffraction features, whereas the RP structure produces a smoother, broader-band spectrum.

Under continuous wetting, water with a refractive index of approximately 1.33 fills the pores and forms a film on the surface, increasing the effective refractive index of the nanosphere layer from approximately $n_e \approx 1.25$ to 1.4. This increases the optical thickness and disrupts the optimal refractive-index gradient between air and silica. Additional reflection also arises at the air–water interface. As a result, the transmittance of the AR structure decreases by 1–3%, the reflectance increases to several percent, and the spectral positions of the minima and maxima associated with the quarter-wave condition shift and become less distinct. The degradation is more pronounced for the ordered HCP structure and weaker for the RP structure because sharp Bragg features are suppressed in the latter.

In the nanodroplet-condensation state, water does not fill the nanoscale relief but instead rests on the tops of the structure as droplets approximately 100 nm in size. The porous AR structure therefore remains predominantly dry, and its effective refractive index and gradient are largely preserved. Transmittance remains high and reflectance low in the visible and near-infrared ranges, although additional losses may occur in the UV owing to scattering and reflection by the droplets. The spectral features in reflectance and transmittance are more pronounced for HCP than for RP, for which they are more strongly smoothed.

A comparison of panels (a) and (b) shows that the HCP layer provides a deeper and narrower reflectance minimum in the dry state but is more sensitive to wetting and changes in the effective refractive index. The RP layer is less resonant, broader-band, and more robust; its spectra vary more gradually upon wetting. In practical terms, random packing is therefore preferable for stable broadband antireflection under real operating conditions, while the superhydrophobic Cassie–Baxter droplet state makes it possible to retain much of the antireflection performance compared with a continuous water film.

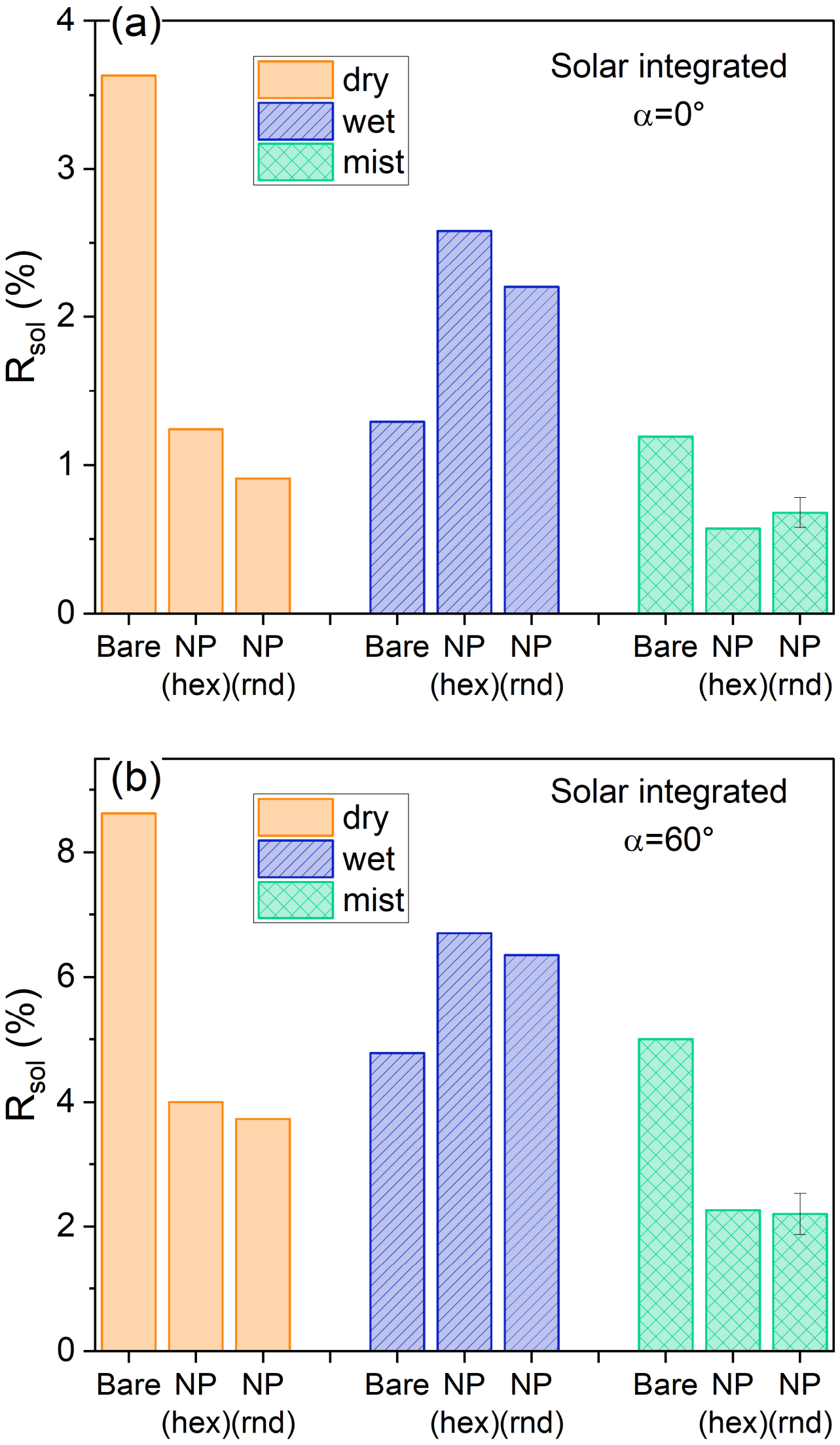

**Fig. 6.** AM1.5G solar-spectrum-integrated reflectance $R_{sol}$ of a bare silica surface (Bare) and $SiO_2$-nanosphere coatings with hexagonal (NP hex) and random (NP rnd) packing under dry (dry), continuous-wetting (wet), and nanodroplet-condensation (mist) conditions at incidence angles of (a) $\alpha = 0°$ and (b) $\alpha = 60°$. $R_{sol}$ values are averaged over the spectrum and polarization states. The spread in the values for the RP layer is also shown by the error bars.

This conclusion is supported by calculations of the solar-spectrum-integrated reflectance of the LTS, shown in Fig. 6. At normal incidence, dry $SiO_2$-nanosphere coatings reduce $R_{sol}$ from approximately 3.5% for bare silica to 1.1–1.3% for both packing arrangements, confirming that the porous layer acts as a graded-index AR coating. The difference between HCP and random packing in the dry state at $\alpha = 0°$ is small because both structures have similar effective refractive indices; however, their responses to wetting differ markedly. For HCP, a continuous water film and condensate increase $R_{sol}$ to 2.2–2.5%, because water fills the pores, raises the effective refractive index, and disrupts the optimal gradient between air and silica. For random packing, wetting instead yields very low $R_{sol}$ values of approximately 0.5–0.7%. This behavior is attributed to the lower packing density, weaker resonant response of the layer, and smoother change in effective refractive index when the voids are filled. Interestingly, a water film also reduces the integrated reflectance of a bare surface to 0.9–1.3%, acting as an additional index-matching layer. This does not alter the fact that, in the dry state, the nanostructured layer already provides a comparable or better result without water.

At oblique incidence, the integrated reflectance of bare silica increases to approximately 8.5%, reflecting the increase in Fresnel losses and the different contributions of the *s*- and *p*-polarized components (see above). The dry nanostructures reduce $R_{sol}$ by approximately a factor of two, to 4.7–4.8%, demonstrating that the graded-index layer remains beneficial at oblique incidence. However, wetting degrades the HCP structure, increasing $R_{sol}$ to 6.3–6.6%, because water increases the optical thickness and effective refractive index, shifts the quarter-wave conditions, and enhances the angular sensitivity of the ordered layer. The randomly packed structure remains at approximately 2.2% in both the wet and mist states, outperforming HCP and the bare surface in terms of both absolute reflectance and robustness to changes in incidence angle and the presence of water. This is consistent with the suppression of Bragg and diffraction resonances in the random structure and with its broader-band antireflection response. Overall, Fig. 6 demonstrates that random packing of $SiO_2$ nanospheres is a more robust ARC configuration under practical conditions, while the superhydrophobic Cassie–Baxter regime makes it possible to maintain low integrated reflectance even during moisture condensation.

# 4. Conclusion

FDTD simulations were performed for antireflection coatings composed of $SiO_2$ nanospheres arranged in either a close-packed (HCP) or random (RP) configuration on a smooth substrate made of the same material. The porous nanosphere layer was shown to provide broadband suppression of Fresnel losses over the 300–1200 nm solar-spectrum range, reducing the integrated reflectance from approximately 3.5% for bare silica to 1.1–1.3% at normal incidence and increasing the transmittance to 98–99%. The ordered hexagonal packing produces a deeper and narrower resonant reflectance minimum, whereas the random particle arrangement yields a smoother, broader-band spectrum, making the RP structure preferable under practical operating conditions.

The effect of wetting on ARC performance differs fundamentally between the two packing arrangements. A continuous water film and condensate increase the integrated reflectance of the HCP structure to 2.2–2.5%, because water fills the pores, increases the effective refractive index, and disrupts the optimal gradient between air and silica. In contrast, wetting reduces the reflectance of the RP structure to 0.5–0.7%, owing to its lower packing density, suppression of sharp Bragg features, and a more gradual change in the effective refractive index when the voids are filled. In the superhydrophobic Cassie–Baxter regime, water droplets rest on the tops of the nanoscale relief, allowing much of the antireflection performance to be retained and avoiding the pronounced degradation associated with a continuous water film.

The analysis of ARC thickness showed that the optimal layer height is approximately 100 nm, which, for spheres with a radius of 50 nm, corresponds to a monolayer HCP structure and is close to the quarter-wave condition in the visible range. Increasing the thickness by increasing the sphere radius leads to a monotonic deterioration in performance owing to stronger Mie scattering and the breakdown of the effective-medium approximation. By contrast, increasing the number of layers while keeping the sphere radius small preserves broadband performance and remains advantageous over bare silica even for relatively thick layers. Although the transmittance of the AR layer generally decreases as the angle of incidence increases, the RP structure exhibits better angular stability than HCP.

The practical recommendation arising from this study is to use random arrangements of monodisperse $SiO_2$ nanospheres with sufficiently small, subwavelength radii when fabricating structured AR coatings, as this provides broadband antireflection that is robust against wetting. Another practical implication is that the effective thickness of the AR layer should be controlled near the quarter-wave optimum, or its appropriate multiples, preferably by adjusting the number of layers rather than the nanoparticle size. Where technologically feasible, the ARC should also be made hydrophobic to establish the Cassie–Baxter regime, thereby preserving its antireflection properties during moisture condensation and precipitation.

**Acknowledgements.** Y.G acknowledges the support from Ministry of Science and Higher Education of the Russian Federation. I.M. and O.M. are partially supported in the framework of the Tomsk Polytechnic University Competitiveness Enhancement Program, Russia.

**Funding.** Ministry of Science and Higher Education of the Russian Federation (IAO SB RAS).

**Disclosures.** The authors declare no conflicts of interest.

**Data availability.** Data underlying the results presented in this paper may be obtained from the authors upon reasonable request.